\pdfoutput=1
\documentclass[
superscriptaddress,
nofootinbib,longbibliography,
onecolumn,
notitlepage,
aps]
{revtex4-2}
\usepackage{amsmath,amsfonts,amssymb,amsthm,amsbsy,mathtools}
\usepackage{graphicx}
\usepackage{dcolumn}
\usepackage{bm}
\usepackage{physics} 
\usepackage{bbold}
\usepackage{mathtools}
\usepackage{xcolor}
\colorlet{MAGENTA}{magenta}
\usepackage{tikz}
\usepackage{tikz-cd}
\usepackage{comment}
\usepackage{subfigure}
\usepackage{comment}
\usepackage{soul}
\usepackage{framed}
\usepackage{mdframed}
\usepackage{csquotes}
\usepackage{appendix}
\usepackage{hyperref}
\newtheorem{theorem}{Theorem}
\usepackage{natbib}
\usepackage[normalem]{ulem}
\usepackage{xcolor}
\usepackage{xspace}
\usepackage{ifthen}
\usepackage{braket}
\usepackage{mathrsfs}
\usepackage{thmtools, thm-restate}
\usepackage{orcidlink}
\usepackage{quiver}
\DeclareMathAlphabet{\mathscrbf}{OMS}{mdugm}{b}{n}

\newtheorem{lemma}{Lemma}

\begin{document}


\title{A toy model for finite gravitational algebras from finite clocks}
\author{\orcidlink{0009-0003-5570-3512} Robin Simmons}\email{robin.simmons@univie.ac.at}
\affiliation{University of Vienna, Faculty of Physics, Vienna Doctoral School in Physics, and Vienna Center for Quantum Science and Technology (VCQ), Boltzmanngasse 5, A-1090 Vienna, Austria}
\affiliation{Institute for Quantum Optics and Quantum Information (IQOQI),
Austrian Academy of Sciences, Boltzmanngasse 3, A-1090 Vienna, Austria}
\begin{abstract}
    The gravitational crossed product is a hyperfinite type II factor, which represents a step between the properly infinite local QFT algebras and hypothesised finite dimensional non-perturbative gravitational algebras. We present an argument based on the limitations of time keeping in the presence of gravity, and derive a toy model of a sequence $N$ energy level clocks, playing the role of reference frames, where we argue for the heuristic bound $N\lesssim \frac1{\sqrt G}$. We define a sequence of algebras of matter and invariant observables, and show that their inductive limits are type III$_1$ and II$_1$ respectively in the appropriate representations. Thus, we provide a concrete hyperfinite construction of the crossed product. Finally, we relate the finite $N$ algebras to the corner proposal.   
\end{abstract}
\maketitle

\section{Introduction}
A few years ago, Witten observed that the crossed product, a key tool in the study of von Neumann algebras, had a natural role to play in quantum gravity \cite{witten_gravity_2022}. It rigorously defines an algebra of observables dressed to a timelike symmetry and `reorientations', and when applied to low-energy quantum gravity leads to a (semi)finite von Neumann algebra of type II for local regions, in contrast to the type III$_1$ that generically arises for undressed QFTs \cite{Fredenhagen1985}. The flurry of research since this result has been wide ranging, extending it to many spacetimes \cite{SciPostPhysCore.7.2.020, penington2023algebrasstatesjtgravity, Chandrasekaran2023An, Jensen2023Generalized}, sharpening the relationship to the generalised second law \cite{PhysRevD.111.025013, Kirklin2025Generalised, tb6y-lsfv}, and expanding on the close relationship with quantum reference frames (QRFs) \cite{Fewster2024Quantum, DeVuyst2025Gravitational, PhysRevD.110.065003}. 

However, a puzzle remains. The central dogma, holography and black hole entropy suggest that a region bounded by a finite area may be described by a finite dimensional quantum system. Yet the crossed product leads to an infinite dimensional, but tracial, factor. Since the crossed product arises when $G\rightarrow 0$, it seems that something more dramatic and non-perturbative is needed for a finite dimensional Hilbert space, which seems confirmed by calculations in JT gravity. Closely related, the quantum reference frame (clock or `observer') used in the crossed product is either ideal or close to ideal. In the language of \cite{10.1209/0295-5075/117/40004, Fewster2024Quantum} they have the `norm-$1$ condition', which means frame states with arbitrarily sharp localisation properties exist. We will argue that this cannot be the case when $G$ is kept finite, and we use this to motivate a sequence of type I (and finite dimensional) algebras that recreate the crossed product. We motivate the regularisation $N$ by a bound between the clock parameters and $G$. Note that a very similar construction appeared in \cite{akers}, motivated by the question of how a factor arises in the large $N$ limit, when holography predicts that bulk algebras should have large centres. 

Our paper contains three main results, theorems $1,2,3$, which respectively prove the validity of the finite $N$ clock, field, and crossed product constructions. Specifically, theorem $1$ shows that our finite $N$ clocks strongly approximate the bounded from below clock used in the crossed product, while theorem 2 and 3 prove that our approximately finite dimensional algebras in their Gibbs state representations, are type III$_1$ and II$_1$ respectively.

This work was first presented in 2025 at the OIST quantum reference frame conference. In the preparation of a longer and more conceptual article with Anne-Catherine de la Hamette, Viktoria Kabel, Lin-Qing Chen, and \v{C}aslav Brukner, we became aware of the independent work \cite{akers}, which shares considerable overlap with the toy model and proves similar results as those presented here, namely a hyperfinite construction of the crossed product from hyperfinite constructions of the QFT and clock. We comment on the overlap and differences between our approaches in section \ref{sec:relation}. As a response this article on the mathematical derivation of the toy model, which was undertaken by the present author, was prepared. The original planned article with the mentioned co-authors will follow, diving deeper into the conceptual aspects of the crossed product and gravitational algebras.

The paper is laid out as follows. In the following subsections we recall the connection between quantum reference frames and the crossed product, and expand on the limits of quantum reference frames imposed by gravity. In section \ref{sec:clocks_fields} we present separate derivations of the clock and field from finite dimensional approximations. This includes a proof that the thermal representation of the field algebra is a type III$_1$ factor. In section \ref{sec:inv} we combine these results to form an invariant algebra of relational observables and re-orientations. We show that this is exactly the crossed product that arises in type reduction. Our approach is similar to Takesaki's original derivation of the hyperfinite type II algebra from the crossed product of a hyperfinite type III$_1$ with its modular group \cite{10.1007/BF02392041}, however we go further by explicitly modelling the clock as a finite dimensional system. 

In section \ref{sec:finiteN} we discuss properties of the algebra away from the infinite $N$ limit, and show that it has a close connection to the corner proposal and edge modes. We speculate about a similar construction for the entire corner symmetry group based on \cite{Donnelly2023Matrix}. This article assumes familiarity with operator theory, although it mostly avoids any direct use of modular theory. 
\subsection{Quantum reference frames and edge modes}
The relationship between quantum reference frames (QRF) and the crossed product was pointed out almost immediately in several QRF formalisms \cite{Fewster2024Quantum, DeVuyst2025Gravitational, PhysRevD.110.065003}. We will view a quantum reference frame as a specification of a reference system algebra $\mathcal R$, a group $G$, a group action $\alpha:G\rightarrow \text{Aut}(\mathcal R)$, and a covariant group POVM $\operatorname{G}:\text{Bor}(G)\rightarrow \mathcal R^+$, so that 
\begin{equation}
    \operatorname{G}(gH)=\alpha_g\operatorname{G}(H).
\end{equation}
The first three elements, the system, group, and group action define a dynamical system. The quantum reference frame allows us to define invariant observables for a main system $\mathcal S$ with a group action $\sigma:G\rightarrow \text{Aut}(\mathcal S)$, and this can be shown to be the crossed product in many cases. 

Roughly, an ideal reference frame occurs when $\mathcal R\cong B(L^2(G))$ and $\alpha_g(\cdot)=U_g\cdot U_g^\dagger$ is the left action, i.e. $(L^2(G), U)$ is the regular representation. The key feature of such a reference frame is that there are (improper) states $\ket{g}$, such that $\braket{g|g'}=\delta_{g'^{-1}g}$. However, this demand need not hold, and choosing that the reference frame was not ideal, but $L^2(\mathbb R_+)\subsetneq L^2(\mathbb R)$, played a major role in the results of \cite{Chandrasekaran2023An}. This choice of non-ideal reference frame is directly linked to the transition from a semifinite type II$_\infty$ to a genuinely finite type II$_1$ factor, with the specific condition proven rigorously in \cite{Fewster2024Quantum}, where it was shown to be closely related to a nuclearity-like condition on the frame. However, we will argue that even that level of imperfectness is insufficient if we wish to go beyond the $G\rightarrow 0$ limit.

\subsection{Limits to resources under gravity}
The idea that arbitrarily good localisation becomes impossible when gravity is considered is not new, and the arguments from there to non-commutative spacetimes, string scales, and spacetime discretisation are well known. Our approach is related, if somewhat different, and can be motivated in the two following ways. 

Firstly, the crossed product for a Schwarzschild black hole starts with with a black hole with area $A$ and mass $M$, and a QFT on its exterior. In order to remove all backreaction and retain only the timelike Killing symmetry, we hold $GM$ fixed and take $G\rightarrow 0$. This sends $M$ to infinity, and so we consider a renormalised mass operator $\delta M=M-\braket{M}$. The area operator is 
\begin{align}
A=&\langle A\rangle
+32\pi G^2\langle M\rangle\delta M\\
&+16\pi G^2
\left((\delta M)^2-\langle(\delta M)^2\rangle\right)+\dots, \\
    \frac{\delta A}{4G}=&8\pi GM\delta M+\dots
\end{align}
which survives the limit to be $\beta_\text{BH}\delta M$, where $\beta_\text{BH}$ is the inverse Hawking temperature. We see that we are quantising only the fluctuations of the area, which generates the timelike Killing symmetry, and leaving the rest as semiclassical. The black hole mass, acting as a clock, is effectively infinite, meaning it is a perfect clock. Conversely, when $G$ is finite, $M$ must be too, and such a system cannot be a perfect clock \cite{Gambini_2004}. 

The second example considers a simple periodic clock with $N$ energy levels evenly spaced by $\Delta E$. There are then two important properties of such a clock. The first is $\mathcal{T}$, the periodicity of the clock, i.e. the longest time the clock can measure, and the second is $\tau$, the shortest time interval it can distinguish. Their values are 
\begin{equation}
    \mathcal{T}=\frac{2\pi}{\Delta E}, \;\; \tau=\frac{2\pi}{N\Delta E}.
\end{equation}
A clock which can measure arbitrarily small time intervals $\tau \to 0$ and arbitrarily large times $\mathcal{T} \to \infty$ requires $\Delta E\rightarrow 0, N\Delta E\rightarrow \infty$. This leads to a Hamiltonian whose spectrum is dense and unbounded, and can thus be identified with an unbounded interval of $\mathbb{R}$. Since such a clock can perfectly distinguish arbitrarily close times and do so indefinitely, we will refer to any clock that does not satisfy these criteria as \emph{imperfect}. Imperfect clocks arise, for example, when the corresponding Hamiltonian is bounded from below. 

If we prepare a quantum clock in a universe with gravity, we encounter new obstacles. The energy of the clock will backreact, changing the geometry of spacetime and reducing its effectiveness as a keeper of time \cite{doi:10.1073/pnas.1616427114, Castro-Ruiz2020Quantum}. Any time state for a perfect clock would have non-zero overlap with arbitrary energy states, and so cannot be localised in any finite region without producing a black hole in at least some branches. The maximum energy $N\Delta E$ determines $\tau$, and also the amount of backreaction. As a simple model, consider a photon clock, where two parallel mirrors reflect a photon back and forth. Without gravity, heavier mirrors will stay better localised for longer, and thus lead to larger $\mathcal{T}$ \cite{PhysRev.109.571}. Taking gravity into account the mirrors will interact and entangle, causing the clock's timekeeping to become more inaccurate over time, reducing $\mathcal{T}$ compared to the case with no gravity. Sufficiently heavy mirrors will collapse into a black hole. We are left with a fundamental conclusion: \textit{there are no perfect clocks in a universe with gravity}. 

A perfect clock can be approached in a universe without gravity. However, with gravity, it has been argued that \cite{AMELINO_CAMELIA_1994,
NG_1995}
\begin{equation}\label{eq:heurisic_bound}
    \tau\gtrsim (\mathcal{T} G)^{\frac{1}{3}},
\end{equation}
which is thought to be a universal bound satisfied only by black holes \cite{Gambini_2004}. The exact form of this bound is not of huge importance to our results, rather the key point is the limit to the quality of the QRF as imposed by gravitational interactions. It is exactly this bound that forces us to have a clock with $\braket{t|t'}\not\sim \delta(t-t')$, and in particular to abandon the norm-$1$ condition, as we formalise now in terms of the resolution width $\tau_\varepsilon$ \cite{BUSCH2007155}.
\begin{lemma}
    The resolution width $\tau_\varepsilon$ is $0$ for all $\varepsilon\in (0,1)$ if and only if the norm-$1$ condition holds. In other words, $G, \mathcal T>0$ and Eq~\eqref{eq:heurisic_bound}imply the norm-$1$ condition fails. 
\end{lemma}
\begin{proof}
    Let $\operatorname{T}$ be a POVM for $\mathbb R$ and recall that
    \begin{equation}
        \tau_\varepsilon:=\inf_\delta \{\delta >0: \sup_\rho \text{tr}(\rho \operatorname{T}([-\delta /2, \delta /2])> 1-\varepsilon\}.
    \end{equation}
     The norm-$1$ condition says that there is a sequence of unit vectors $\psi_n$ such that 
    \begin{equation}
        \braket{\psi_n,\operatorname{T}(I)\psi_n}\rightarrow 1.
    \end{equation}
    Let $\tau_\varepsilon >0$ for some $1>\varepsilon>0$. Then for any $t< \tau_\varepsilon$
    \begin{equation}
        \lim_n\braket{\psi_n, \operatorname{T}([-t/2, t/2])) \psi_n}\leq \sup_\rho \text{tr}(\rho \operatorname{T}([-t/2, t/2]))\leq 1-\varepsilon.
    \end{equation}
    and so the norm-$1$ condition fails. Since the norm-$1$ condition immediately implies $\tau_\varepsilon=0$, we are done. 
\end{proof}
Motivated by the bound, we will consider a sequence of improving clock models labelled by the number of energy levels $N\in \mathbb{N}$. In order to do so, we will parametrise $N$ and $\Delta E$ by $M\in \mathbb N_0$ and $\Delta E_0>0$ using the choices
\begin{equation}
    N=4^M, \;\;\Delta E=\Delta E_0/2^M. 
\end{equation}
The reason for this seemingly strange choice of parametrisation is that $4^M$ is the number of energy levels with gap $\Delta E_0/2^M$ and maximum energy $\Delta E_02^{-M}(4^M-1)=\Delta E_0(2^M-2^{-M})$. This ensures that as $M$ grows, the maximum energy grows and the energy gap shrinks.
Computing the clock parameters, we find
\begin{align}\label{eq:clock_param}
    \mathcal T=\frac{2^{M+1}\pi }{\Delta E_0}, \;\;\tau=\frac{ 2^{-M+1}\pi}{\Delta E_0},\;\;
    \frac{\tau^3}{\mathcal T}
=\frac{4\pi^2 }{\Delta E_0^2}2^{-4M}=\frac{4\pi^2 }{\Delta E_0^2}N^{-2}
\end{align}
Using Eq.~\eqref{eq:heurisic_bound} as a heuristic, we can associate $G_N\sim  \frac{1}{N^2}$ and thus relate the large-$N$ limit with the limit of vanishing gravitational interaction. We can roughly think of gravity as enforcing an IR-UV regulator on the clock, as
\begin{equation}
    \tau^{3}/\mathcal T= \frac{4\pi^2\Delta E}{(E_\text{max}+\Delta E)^3}=\frac{4\pi^2\Delta E}{E_\text{max}^3}+\dots 
\end{equation}
where we recall that $\Delta E$ is the smallest energy gap, and $E_\text{max}$ the largest energy mode. The idea of regulated clock states being used to derive the crossed product entropy (differences) also appeared in \cite{PhysRevD.111.025013}. The difference here is that we consider a clock that has a finite number of energy levels, rather than one prepared in an imperfect state that still has overlap with arbitrarily high energy states. It is interesting to note that our choice gives $G\sim N^{-2}$, the scaling observed in holography and matrix models, although we do not claim any connection between these different notions of `$N$'. 

We have recalled some arguments that gravity provides a fundamental limit to the quality of a clock. Finally, we have sketched a family of quantum clocks that are indexed by $N\sim 1/\sqrt G$. Now we construct these clocks explicitly.
\section{Clocks and fields}\label{sec:clocks_fields}
In this section we construct the key components of the toy model. Specifically, we construct families of clocks and matter degrees of freedom as approximately finite dimensional (AFD) algebras, and study their limits. In both cases we find agreement with the continuum ingredients of the crossed product, namely a bounded from below clock Hamiltonian $P$ acting on $L^2(\mathbb R_+)$, and a hyperfinite type III$_1$ factor.  
\subsection{Clocks}
Motivated by the limitations of clocks in gravitational fields, we construct a family of imperfect, periodic clocks, with the parameters laid out in Eq~\eqref{eq:clock_param}. Holevo initiated a comprehensive study of covariant POVMs and specifically time POVMs, see \cite[Section 3.8 and Chapter 4]{holevo}, in terms of their energy kernels $K$. We will construct our clocks first explicitly via discrete Hamiltonians, then relate them to Holevo's representation.

Our family of periodic clocks follows from the following Hamiltonians $P_N\in M_N(\mathbb C)$, defined by
\begin{equation}
    P_N=\Delta E_N\sum_{n=0}^{N-1}n\ket n\bra n
\end{equation}
and the time states 
\begin{equation}
    \ket{t}:=\frac{1}{\sqrt N}\sum_{n=0}^{N-1}e^{-in\Delta E_Nt}\ket{n}.
\end{equation}
There is a natural map, an embedding $\delta_N:M_N(\mathbb C)\hookrightarrow M_{4N}(\mathbb C)$ with action $\delta_N: O\mapsto O\otimes 1_{M_4(\mathbb C)}$. With the previous definitions, we can define a sequence of `clock' POVMs $\operatorname{T}_N:\text{Bor}(\mathcal T\operatorname{U}(1))\rightarrow M_N(\mathbb C)$, namely
\begin{equation}
    \operatorname{T}_N(I)=\frac1{\tau_N} \int_I \text{d}t\ket{t}\bra t.
\end{equation}
It is easy to see that they are normalised,
\begin{equation}
    \text{T}_N([0,\mathcal{T}])=\frac{N}{\mathcal T} \int_0^{\mathcal{T}}\text{d}t \ket{t}\bra{t}=\frac{1}{\mathcal{T}}\int_0^\mathcal{T} \text{d}t \sum_{n,m=0}^{N-1}e^{-it\Delta E(n-m)}\ket{n}\bra{m}=\sum_{n=0}^{N-1}\ket{n}\bra{n}=1_{M_N(\mathbb C)},
\end{equation}
where we have used that 
\begin{equation}
    \delta_{n,m}=\frac{1}{2\pi}\int_0^{2\pi}\text{d}\theta e^{-i\theta(n-m)},
\end{equation}
and covariant, as 
\begin{equation}
    e^{-itP}\operatorname{T}_N(I)e^{itP}=\frac1{\tau_N} \int_I \text{d}t'\;e^{-it P_N}\ket{t'}\bra{t'}e^{itP_N}=\frac1{\tau_N} \int_I \text{d}t'\;\ket{t'+t}\bra{t'+t}=T_N(I+t).
\end{equation}
By normalisation,
\begin{equation}
    \operatorname{T}_N(I)\leq \frac{|I|}{\tau_N},
\end{equation}
and so the norm-$1$ condition does not hold. These observables are each elements of the matrix algebras $M_N(\mathbb C)$. If we wish to more directly compare these to the construction in \cite{Chandrasekaran2023An}, we should construct these as observables on the same Hilbert of positive energy wavefunctions. If we consider the Hilbert space $\mathcal H_+=L^2(\mathbb R_+, \text{d}p)$ then we can recall that there is a `canonical' choice of covariant time POVM $\hat {\operatorname{T}}$ defined by \cite{holevo}
\begin{equation}
    \braket{\psi, \hat{\operatorname{T}}(I)\phi}_\mathcal H=\frac{1}{2\pi}\int_I\text{d}t\int_0^\infty \text{d}p\text{d}p' K(p,p')\psi(p)^*\phi(p')e^{-it(p-p')},
\end{equation}
where $K$ is $1$ almost everywhere on $[0,\infty)^2$. To construct the periodic clocks in $\mathcal H_+$, we note the following decomposition
\begin{equation}
    \mathcal H_+\simeq \bigoplus_{j=0}^\infty L^2([j\Delta E_N, (j+1)\Delta E_N))\cong l^2(\mathbb N_0)\otimes L^2([0, \Delta E_N)) \cong \mathbb C^N\otimes l^2(\mathbb N_0)\otimes L^2([0, \Delta E_N)).
\end{equation}
We denote the embedding $v_N: \ket{n}\bra{m}\mapsto \ket{n}\bra{m}\otimes 1_l\otimes 1_L$ and note that it is unital and $\hat{\operatorname{T}}_N(I):=v_N(\operatorname{T}_N(I))$ and likewise for $\hat P_N$. Further, we define $\delta_N:M_N(\mathbb C)\rightarrow M_{4N}(\mathbb C)$ by $O\mapsto O\otimes 1_4$. It follows from the identification of $\mathbb C^N\otimes l^2(\mathbb N_0)\cong \mathbb C^{4N}\otimes l^2(\mathbb N_0)$ that  
\begin{equation}
    v_{4N}\circ \delta_N=v_N.
\end{equation}
 
\begin{lemma}
    The image $\hat T_N(I)$ is defined by the distributional kernel
    \begin{equation}\label{eq:holevo}
        K_N(p,p')=\Delta E_N\sum_{k=0}^\infty\sum_{n,m=0}^{N-1}\int ^{\Delta E_N}_0\text{d}\mathcal e\delta(p-(kN+n)\Delta E_N-e)\delta(p'-(kN+m)\Delta E_N-e).
    \end{equation}
\end{lemma}
\begin{proof}
Using the Hilbert space decomposition, we can write $p=kN\Delta E_N+n\Delta E_N+e$ and thus
\begin{equation}
    \psi=\sum_{n=0}^{N-1}\sum_{k=0}^\infty \ket{n}\ket{k}\otimes \psi(kN\Delta E_N+n\Delta E_N+e).
\end{equation}
Consider
\begin{align}
    \braket{\psi, v_N(\ket{n}\bra{m})\phi}=&\sum_{k=0}^\infty\int_0^{\Delta E_N}\text{d}e\psi^*(kN\Delta E_N+n\Delta E_N+e)\phi(kN\Delta E_N+m\Delta E_N+e), \\
    \braket{\psi, v_N(\operatorname{T}_N(I))\phi}=&\frac{\Delta E_N}{2\pi}\sum_{k=0}^\infty\int_0^{\Delta E_N}\text{d}e\int _I\text{d}t\sum_{n,m=0}^{N-1}\\&\times\psi^*(kN\Delta E_N+n\Delta E_N+e)\phi(kN\Delta E_N+m\Delta E_N+e)e^{-it\Delta E_N(n-m)}, \\
     \braket{\psi, v_N(\operatorname{T}_N(I))\phi}=&\frac1{2\pi}\int \text{d}p\text{d}p'\text{d}t \; K_N(p,p')e^{-it(p-p')}\psi^*(p)\phi(p').
\end{align}
Using $p-p'=\Delta E_N(n-m)$, we arrive at Eq~\eqref{eq:holevo}.
\end{proof}
The following theorem establishes that the above constructions recover the Chandrasekaran, Longo, Penington, and Witten \cite{Chandrasekaran2023An} (CLPW) construction. Specifically, we show that $\hat {\operatorname{T}}_N\rightarrow \hat{\operatorname{T}}$ as a POVM in the strong operator topology, and that $\hat{\operatorname{T}}$ is the covariant POVM associated to $\Pi_+P\Pi_+$. We leave the proof to the appendix. 
\begin{theorem}\label{lemma:clocks}
    For any measurable subset $I$ of $\mathbb R$, it follows that 
    \begin{equation}
        \hat{\operatorname{T}}_N(I)\rightarrow \hat{\operatorname{T}}(I)
    \end{equation}
    strongly on $\mathcal H$. We also have $\hat P_N$ such that
    \begin{equation}\label{eq:cov}
        e^{-it\hat P}\hat{\operatorname{T}}(I)e^{it\hat P}=\hat{\operatorname{T}}(I+t),\;\; e^{-it\hat P_N}\hat{\operatorname{T}}_N(I)e^{it\hat P_N}=\hat{\operatorname{T}}_N(I+t),
    \end{equation}
    where $\hat P=\Pi_+P\Pi_+$ and $\Pi_+:L^2(\mathbb R,\text{d}p)\rightarrow L^2(\mathbb R_+, \text{d}p)$.  
\end{theorem}
We have shown that there is a natural discrete clock construction which can be embedded into $L^2(\mathbb R_+)$, and which approximates the dynamical system used in the crossed product in strong operator topology. 
\subsection{The AFDs}
The clocks defined in the previous section give us a sequence of quantum reference frames, and so we naturally want to consider the system(s) that we can access relative to them. An obvious choice would be the type III$_1$ QFT algebra assigned to a local region, however geometric modular flows have no non-trivial periodic orbits. That implies that the resulting crossed product would not contain dressed matter observables. Instead, we consider a model where we have access only to a finite number of degrees of matter freedom, limited by similar UV and IR constraints as the clock, evolving under a discrete Hamiltonian $H_N$. It is easy to see that the $G$-twirl enforces that the Hamiltonian $H_N$ has the same spectral gaps as $P_N$, although the degeneracy need not (and in fact must not) be the same\footnote{In fact the matter Hamiltonian could contain any energy gaps, however they would not contribute to the invariant algebra. }. We will show that there is a natural approximately finite dimensional algebra (AFD) that models a regularised QFT, and that carefully taking the limit will indeed give a type III$_1$ factor.

Given a sequence of $C^*$ algebras $\mathcal A_L$ and embedding $*$-homomorphisms $\phi_L:\mathcal A_L\hookrightarrow\mathcal A_{L+1}$ that preserve the identity, $\phi_L(1_L)=1_{L+1}$, we can define the approximately finite dimensional (AFD) algebra
\begin{equation}
    \mathcal A_\infty=\cdots \mathcal A_L\overset{\phi_L}\longrightarrow\mathcal A_{L+1}\cdots
\end{equation}
as the direct limit. In other words, we view $\phi_L(\mathcal A_L)$ as a subalgebra of $\mathcal A_{L+1}$ and $\mathcal A'_L:=\cdots\phi_{L+1}\circ\phi_L(\mathcal A_L)$ as a subalgebra of $\mathcal A_\infty$ for all $L$, so that the approximating finite dimensional subalgebras $\mathcal A'_L$ form a dense set 
\begin{equation}
    \mathcal A_\infty=\overline{\bigcup_L\mathcal A'_L}^{\|\cdot\|}.
\end{equation}
For example, for the clock we have $\mathcal C^j=M_4(\mathbb C)$ and $\mathcal C_N= M_{N}(\mathbb C)=\bigotimes_{j=1}^{\log_4 N} \mathcal C^j$ and the embeddings $\delta_N$. 

Generally, these algebras will contain a large number of sectors that we will not care about. But with a careful choice of Gibbs state, or rather sequence of Gibbs states, we can define a von Neumann factor, whose properties and thus type depend on the spectrum of the associated Hamiltonians for each algebra $\mathcal A_L$. For the QFT, we consider the following choice of AFD, taking $d_j=2^{2j-1}+2$,
\begin{equation}
    \mathcal A_N=\bigotimes_{j=1}^{\log_4 N}\mathcal A^j, \;\; \mathcal A^j=M_{d_j}(\mathbb C).
\end{equation}
and Hamiltonians 
\begin{align}
    H^j&=2^{-j}\sum_{k=0}^{2^{2j-1}+1}k\ket{k}\bra k, \\
    H_N&=\Delta E_0\sum_{j=1}^{\log_4 N} 1\otimes \dots \otimes H^j\otimes \dots \otimes 1.
\end{align}
Note that we will use the notation that superscripts represent individual factors, states etc, e.g. $\mathcal A_j=1\otimes \cdots M_{d_j}(\mathbb C)\otimes \cdots 1$ while subscript represents the cumulative product e.g. $\mathcal A^M=\mathcal A_1\otimes \mathcal A_2\cdots \otimes \mathcal A_M\otimes \cdots 1$. The algebra we are constructing is known as a uniformly hyperfinite algebra (UHF), and we denote the limit algebra by 
\begin{equation}
    \mathcal A_\infty =\bigotimes_{j=1}^\infty M_{d_j}(\mathbb C).
\end{equation}

We can check the spectra of $H_N$ and see that they match the clock model we have proposed
\begin{equation}
    \text{spec}(H_N)=\Delta E_02^{-M}\{0, 1, \dots , 4^M-1\}=\{0, E_02^{-M}, \dots E_0(2^{M}-2^{-M})\}.
\end{equation}
Since $H_{4N}=H_{N}\otimes 1_{4N\backslash N}+\bigotimes_{j=1}^s 1_{j}\otimes h_{4N}$, and $\mathcal A_{4N}=\mathcal A_N\otimes \mathcal A^{4N}$, we can easily show that there is a unital embedding that preserves the Gibbs states associated to  $H_N$. Let 
\begin{equation}
    \phi_N(O)=O\otimes 1_{4N},
\end{equation}
be that unital inclusion $\mathcal A_{N}\hookrightarrow \mathcal A_{4N}$ and let 
\begin{equation}
    \omega_N(\cdot):=\frac{1}{Z_N}\text{tr}(e^{-H_N}\cdot)
\end{equation}
be the Gibbs state. Then
\begin{equation}
    \omega_{4N}(\phi_N(O))=\frac1{Z_{4N}}\text{tr}(e^{-H_{4N}}O\otimes 1^{4N}).
\end{equation}
Since $H_{4N}$ is additive, the normalisation and Gibbs factor is multiplicative: $Z_{4N}=Z_N \text{tr}(e^{-h_{4N}})=Z_NZ^{4N}$ and $e^{-H_{4N}}=e^{-H_N}\otimes e^{-H^{4N}}$. Thus
\begin{equation}
  \omega_{4N}(\phi_N(O))=\frac1{Z_N}\text{tr}(e^{-H_N}O).
\end{equation}

The importance of persevering the Gibbs expectation value is that we can then see that the state $\omega^\infty=\bigotimes \omega^N$ on $\mathcal A^\infty$ restricts to the finite $N$ states
\begin{equation}
    \omega_\infty|_{\mathcal A'_M}=\omega_M.
\end{equation}
It means that the modular dynamics due to $H_{4N}$ restrict to those generated by $H_N$ on the subalgebra $\phi_N\mathcal A_N$ and so on. This consistency condition also allows us to define a unique GNS representation $(\pi_\omega, \mathcal H_\omega, \Omega)$ where 
\begin{equation}
     \pi_\omega(\mathcal A_\infty)''=\overline{\bigcup_{N=1}^\infty\pi_\omega(\mathcal A_N)''}^\text{SOT}
\end{equation}
as a strong operator topology (SOT) closure of an increasing union of algebras.  Thus it is a hyperfinite von Neumann algebra, and since every product state GNS representation of a UHF is a factor, it is also a factor \cite[Prop III.3.1.3]{Blackadar:2006zz}. The theory of hyperfinite von Neumann algebras is rich, and in the case where they are factors, the classification is completed up to isomorphism. In the next section, we will show that this algebra is type III$_1$ and thus a reasonable model of a local QFT algebra, which are type III$_1$ factors \cite{Fredenhagen1985}. 
\subsection{The field algebra}
Following on from Murray and von Neumann, and Powers, the Araki-Woods construction \cite{Araki1968-qn} allows us to classify the representations of AFDs that are infinite tensor products of finite type I (ITPFI) or UHF. Our sequence of algebras $\mathcal A_M$ is exactly of this form, recalling that $\mathcal A_{4N}=\mathcal A_N\otimes \mathcal A^{4N}$. Their notation for an ITPFI is $(\mathcal A^N, \rho^N)$, where $\rho^N=e^{-H^N}/Z^N$. 

The main tool at our disposal is the ratio set $r_\infty$, which is determined by the eigenvalues of $e^{-h_M}/Z_M$. Araki and Woods \cite{Araki1968-qn} showed that the non-zero part of the ratio set is a closed subgroup of $G=(\mathbb R_+, \times)$, and that the exact subgroup determines the type of 
\begin{equation}
    \mathfrak A:=\pi_\omega(\mathcal A_\infty)''.
\end{equation}
Specifically, if $r_\infty=G$ itself, then we have a type III$_1$ factor. We will use the fact that our choice of Hamiltonians means $\text{spec}H_N=\text{spec}H^N\subset \text{spec}H^{4N}$ for any $N$. In other words, each level we introduce contains the spectrum of the Hamiltonians of the all the proceeding factors. This leads to a robustness of the spectrum against perturbations, which is essentially what the Connes' spectrum measures. We summarise the results of this subsection in the following theorem.
\begin{theorem}
    $r_\infty(\mathcal A^N, \omega^N)=[0,\infty)$. Thus, $ \mathfrak A:=\pi_\omega(\mathcal A_\infty)''$ is a type III$_1$ hyperfinite factor, and is unique up to isomorphism. 
\end{theorem}
We spend the rest of this subsection proving this theorem. Given the ITPFI $\mathfrak A$ with factors $(\mathcal A^N, \rho^N)$, $x\in r_\infty(\mathcal A^N, \omega^N)$ if 
\begin{enumerate}
    \item there exists a strictly monotonic sequence in $4^\mathbb N$.
    \item disjoint subsets $K_n^{1/2}$ of the spectrum of $\rho_n$.
    \item bijections $f_n:K_n^1\rightarrow K_n^2$
\end{enumerate}
such that 
\begin{align}\label{eq:ratioset_con}
    \lim_n\max_{\lambda\in K_n^1}\left|\frac{f_n(\lambda)}{\lambda}-x\right|=0, \;\;\sum_{n\in 4^\mathbb N}\sum_{\lambda\in K_n^1}\lambda=\infty.
\end{align}
This ensures that the eigenvalue ratios have sufficient weight. We now use the fact that for a `late' enough tensor factor, the Hamiltonian is arbitrarily fine-grained.

Recall that $d_j=2^{2j-1}+2$ and define $\epsilon_j:=\Delta E_0\,2^{-j}$. The eigenvalues of the individual Gibbs density matrices $\rho^N$ are then $  \lambda_{j,k}
=\frac{e^{-k\epsilon_j}}{Z^j}$. 
Fix \(r\in\mathbb N\) and consider the energy gap $a_r:=\Delta E_0\,2^{-r}$. For every \(j\geq r\), we have the exact identity $a_r=2^{j-r}\epsilon_j$. Consequently, every sufficiently late tensor factor contains pairs of Gibbs eigenvalues whose ratio is exactly
\begin{equation}
    \frac{\lambda_{j,k+2^{j-r}}}{\lambda_{j,k}}
=e^{-a_r}.
\end{equation}
We now need to find, for all sufficiently large $j$, two disjoint sets of eigenvalues with this ratio. As we saw, the eigenvalues in the ratio must be separated by $2^{j-r}$, so we define the two disjoint index sets as
\begin{align}
K_j^1&=\{0,\ldots,2^{j-r}-1\},\\
K_j^2&=\{2^{j-r},\ldots,2^{j-r+1}-1\},
\end{align}
for sufficiently large $j$, and the bijection $f_j:K_j^1\to K_j^2,
\qquad k\mapsto k+2^{j-r}$. The first of the conditions in Eq~\eqref{eq:ratioset_con} is then automatically satisfied. Furthermore, summing the geometric series gives
\begin{align}
    \sum_{k\in K_j^1}\lambda_{j,k}
=
\frac{1-e^{-\epsilon_j2^{j-r}}}
{1-e^{-\epsilon_jd_j}}
&=
\frac{1-e^{-a_r}}
{1-e^{-\epsilon_jd_j}}\geq 1-e^{-a_r}>0, \\
\implies\sum_j\sum_{k\in K_j^1}\lambda_{j,k}&=\infty.
\end{align}
Thus, $x=e^{-\Delta E_0\,2^{-r}}\in r_\infty(\mathcal A^N, \omega^N)$, 
for every $r\in \mathbb N$. Since the non-zero part of $r_\infty$ is closed under multiplication, $x^n\in r_\infty(\mathfrak A)$ and by density, $r_\infty(\mathfrak A)=[0,\infty)$. Therefore, by the Araki–Woods classification, $\mathfrak A$ is a type III$_1$ factor.

\section{Invariant operators}\label{sec:inv}
In the previous section we have constructed models of a sequence of clocks and a sequence of `matter' degrees of freedom. The Hamiltonian constraint in gravity implies that we should consider only the joint invariant observables as physically accessible. More concretely, we expect that any measurement of the field should occur at a time specified by a physical clock, not some background time. The set of operators that encode ``measure $A$ on the field at clock time $t$'' can be produced from the field observables via the $G$-twirl or $\yen$-map, and are called relational observables. They form a subspace of the entire invariant observables. We construct both spaces now. 
\subsection{Relational observables}
The Yen map or relativisation map $\yen:\mathcal S\rightarrow \mathcal S\otimes \mathcal R$ for a group $G$ constructs dressed or relational operators for a dynamical system $(\mathcal S, G,\alpha)$ relative to a reference frame $(\mathcal R, G,\beta, \operatorname{G})$ as follows
\begin{equation}
    \yen(O)=\int_G O_g\otimes \text{dG}(g).
\end{equation}
In our case, the $\yen_N$-map $\mathcal A_N\rightarrow \mathcal A_N\otimes \mathcal C_N$ is 
\begin{equation}
    \yen_N(O)=\int_0^{\mathcal T}e^{-itH_N}Oe^{itH_N}\otimes \text{dT}_N(t).
\end{equation}
The invariance of these operators is immediate:
\begin{equation}
\alpha_h\otimes\beta_h(\yen(O))=\int_G\text{d}\alpha_{hg}(O)\otimes \text{dG}(hg)=\int_{Gh^{-1}}\alpha_{g}(O)\otimes \text{dG}(g)=\yen(O).
\end{equation}
The existence of this integral holds immediately in our finite dimensional case \cite[Section 4]{Loveridge2018Symmetry}. The invariant operators form a subset of the kinematical algebra $\mathcal S\otimes \mathcal R$, denoted $(\mathcal S\otimes \mathcal R)^{\alpha\otimes \beta}$, also known as the fixed point of the group action $\alpha\otimes \beta$. It holds that the relational observables form a subspace of the invariant observables,
\begin{equation}
    \yen(\mathcal S)\subseteq (\mathcal S\otimes \mathcal R)^{\alpha\otimes \beta},
\end{equation}
where the missing invariant operators are generated by the `reorientations' $e^{itP_N}$. In general, $\yen$ fails to preserve the product, and so its image will generally fail to be an algebra. However, the invariant operators do. The map 
\begin{equation}
    I:\mathcal S\otimes \mathcal R\rightarrow (\mathcal S\otimes \mathcal R)^{\alpha\otimes \beta},
\end{equation}
is given by the ergodic average over $\alpha\otimes\beta$, when it exists, and is a conditional expectation. In the next section, we specialise to $\mathcal A_N\otimes \mathcal C_N$, and note the following result.  
\begin{lemma}\label{lemma:crosed_by_clocks}
    Let $\alpha$ be the representation on $B(\mathcal H_\omega)$ of the group action on $\mathcal A_\infty$ and $\beta$ the flow generated by $\hat P_+$ on $B(L^2(\mathbb R_+))$. We have the following equality,
    \begin{equation}
        (\mathfrak A\otimes B(L^2(\mathbb R_+)))^{\alpha\otimes \beta}=\Pi_+\mathfrak A \rtimes_\alpha \mathbb R \Pi_+,
    \end{equation}
    namely the invariant algebra is a compression of the  crossed product by $\alpha$.  
\end{lemma}
\begin{proof}
    Our proof relies on the results proved in \cite[Section 11]{10.1007/BF02392041}. Specifically, the crossed product of $(\mathfrak A_N, \mathbb R, \alpha'|_{\mathfrak A_N})$ by the action of $\mathbb R$ corresponds to the invariant algebra with the dynamical system $(B(L^2(\mathbb R)), \mathbb R,\beta')$ where $\alpha'$ is a modular flow on the limit $\mathfrak A$, $\beta'$ is generated by $\hat P$. It is shown to be a hyperfinite type II$_\infty$ factor in the inductive limit, and that its compression to $\beta$ is given by $\Pi_+$. By the commutation theorem for crossed products, this gives
    \begin{equation}
        (\mathfrak A_N\otimes B(L^2(\mathbb R_+))^{\alpha'|_{\mathfrak A_N}\otimes \beta}
        \simeq\Pi_+\mathfrak A_N\rtimes_{\alpha'|_{\mathfrak A_N}}\mathbb R\Pi_+\rightarrow 
        \Pi_+\mathfrak A\rtimes_{\alpha'}\mathbb R\Pi_+.
    \end{equation}
    What remains for us to show that $\alpha$ is the modular flow associated to $\omega_N$ at each $N$, and in the limit associated to $\Omega$. This is quite easy to see at finite $N$. Let $O\in \mathcal A_N$
    \begin{equation}
        \alpha_N^{t}(\pi_\omega(O))=\pi_\omega(e^{-itH_N})\pi_\omega(O)\pi_\omega(e^{itH_N})=\pi_\omega(\rho_N^{it})\pi_\omega(O)\pi_\omega(\rho^{-it}_N)=\alpha^t(\pi_\omega(O)).
    \end{equation}
    Since $\omega_\infty$ is an infinite product state and is compatible with the embeddings, the flow $\alpha$ restricts to $\alpha_N$ on $\mathfrak A_N$. Thus, $\alpha$ is the modular flow for $\Omega$, and Takesaki's results apply. 
\end{proof}
In the next section we go a step further than \cite{10.1007/BF02392041} by considering an explicit hyperfinite construction of the clock. 

\subsection{The crossed product}
Having constructed a sequence of algebras of invariant operators, we now wish to study its limit. We will show that its limit in the Gibbs representation is indeed the continuum crossed product. We define the algebras and Hamiltonians as follows,
\begin{align}
K^{N,N'}&:=H^N\otimes 1+1\otimes P^{N'}, \;\; K_{N,N'}:=H_N\otimes 1+1\otimes P_{N'}, \\ 
K_N&:=K_{N,N}, \; \; P_{N}=P_{N,N}, \\
\mathcal B_{N,N'}&:=\mathcal A_N\otimes \mathcal C_{N'}, \;\; \widehat{\mathcal B}_{N,N'}:=(\mathcal A_N\otimes \mathcal C_{N'})^{K_{N,N'}},\\
     \widehat{A}_N&:=(\mathcal A_N\otimes M_{N}(\mathbb C))^{K_N}=(\mathcal B_{N,N})^{K_N}.
\end{align}
When considering the kinematical algebras, we have another AFD which is in fact another UHF, where the embedding maps $\phi_N\otimes \delta_N$ act in the same way as for the field algebras: $O\mapsto O\otimes 1_{\mathcal A^N}\otimes 1_{M_4(\mathbb C)}$ and we see that the preservation of the Gibbs states $\sigma_N=\omega_N\otimes \theta_N$ associated to $K_N=H_N\otimes 1+1\otimes P_N$ is immediate. 

The invariant algebras, by contrast, are neither factors nor UHF. Their structure is, however, considerably simplified by our embedding maps, which ensure that the image of the invariant operators at level $N$ is still invariant at level $4N$.
\begin{lemma}\label{lemma:inv2inv}
    For all $N$, we have 
    \begin{equation}
    \phi_N\otimes \delta_{N'}[\widehat{\mathcal B}_{N,N'}]\subset \widehat{\mathcal B}_{\tilde N,\tilde N'},
\end{equation}
where $\tilde N\geq N, \tilde N'\geq N'$,
and so the embedding maps $\gamma_N:\phi_{N'}\otimes \delta_N|_{\widehat{\mathcal B}_{N,N'}}$ and invariant algebras define an AFD on the diagonal $N=N'$. 
\end{lemma}
\begin{proof}
    Consider the self-adjoint operator $Q\in M_N(\mathbb C)$ and $Q'\in M_M(\mathbb C)$, and $\varphi:O\mapsto O\otimes 1_M$. Then we want to show that 
    \begin{equation}
        \varphi_M(M_N(\mathbb C)^Q)=M_N(\mathbb C)^Q\otimes 1_M\subset (M_N(\mathbb C)\otimes M_M(\mathbb C))^{Q\otimes 1_M+1_N\otimes Q'}.
    \end{equation}
    Let $O\in M_N(\mathbb C)^Q$ and then consider $\varphi(O)=O\otimes 1_M$. By definition,
    \begin{equation}
        [\varphi(O), Q\otimes 1_M+1_N\otimes Q']=[O, Q]\otimes 1_M=0,
    \end{equation}
    and so $\varphi(O)\in (M_N(\mathbb C)\otimes M_M(\mathbb C))^{Q\otimes 1_M+1_N\otimes Q'}$. 
\end{proof}
Having defined the AFD, we now want to see what properties its representation has. Specifically, we wish to determine the type of 

\begin{equation}
    \widehat{\mathfrak A}:=\pi_{\hat\sigma}(\widehat{\mathcal A}_\infty)'', \:\;  \widehat{\sigma}_\infty=\sigma_\infty|_{\widehat{\mathcal A}_\infty}.
\end{equation}
There are several approaches we could take. Given a $C^*$-algebra, the set of traces forms a convex set, whose extremal points are called extremal traces. GNS representations of extremal traces are factors, however in our case this is only an asymptotic property and does not hold at finite $N$, unlike the standard construction of a type II$_1$ factor \cite{ando_crash_nodate}. 

Instead, we take a different approach, which highlights the unusual choice of clock state in the kinematical construction of the continuum crossed product as shown in CLPW, where the state used is $\omega_\text{Bunch-Davies}\otimes \vartheta$ and $\vartheta$ is pure. The proof is given in the appendix.

\begin{theorem}\label{thrm:typeII}
    The algebra $\widehat{\mathfrak A}:=\pi_{\hat\sigma}(\widehat{\mathcal A}_\infty)''$ is a hyperfinite type II$_1$ factor, and is unique up to isomorphism. It is isomorphic to the CLPW algebra. 
\end{theorem}
\section{The algebra at finite $N$}\label{sec:finiteN}
Having established that our construction does indeed provide a hyperfinite construction of the crossed product and its constituent parts, we examine the properties of this algebra are at finite $N$. As noted before, this algebra is not a factor, instead it takes the form
\begin{equation}
    \widehat{\mathcal A}_N=\bigoplus_{k\in \text{spec}K_N} \widehat{\mathcal A}_{(k)}
\end{equation}
where $\widehat{\mathcal A}_{(k)}\cong M_{D_k}(\mathbb C)$ are factors. Letting $\widehat{Z}_N=\text{tr}(e^{-K_N})$, we have that 
\begin{equation}
    \hat\sigma_N(\widehat{O})=\frac1{\widehat{Z}_N}\text{tr}(\widehat Oe^{-K_N})=\sum_{k\in \text{spec}K_N} \frac{e^{-k}}{\widehat{Z}_N}\text{tr}(\widehat O_{(k)}),
\end{equation}
where $\widehat{O}=\bigoplus_{k\in \text{spec}K_N}\widehat{O}_{(k)}$. We can immediately recognise that this is a trace. Specifically, we see from $[\widehat{\mathcal A}_N, K_N]=0$ that
\begin{equation}
\hat\sigma_N(\widehat{O}\widehat{O}')=\frac1{\widehat{Z}_N}\text{tr}(\widehat O\widehat{O}'e^{-K_N})=\frac1{\widehat{Z}_N}\text{tr}(\widehat Oe^{-K_N}\widehat{O}')=\frac1{\widehat{Z}_N}\text{tr}(\widehat{O}'\widehat Oe^{-K_N})=\hat\sigma_N(\widehat{O}'\widehat{O}).
\end{equation}

We can massage this into a more recognisable form by noting that $\widehat{Z}_N=Z_NZ'_N$ where $Z'_N=\text{tr}(e^{-P_N})$,
\begin{align}
\hat\sigma_N(\widehat{O})&=\frac1{\widehat{Z}_N}\text{tr}(\widehat Oe^{-K_N})=\frac{1}{Z_N}\frac{1}{Z'_N}\text{tr}(\widehat{O}e^{-H_N}\otimes e^{-P_N})\\=&\frac{1}{Z_N}\frac{1}{Z'_N}\sum_{p\in \text{spec}(P_N)}\text{tr}_\mathcal A(\bra{p}\widehat O\ket{p}e^{-{H_N}})e^{-p}=\frac{1}{Z'_N}\sum_{p\in \text{spec}(P_N)}\frac{1}{Z_N}\text{tr}_\mathcal A(O_pe^{-{H_N}})e^{-p}\\=&\frac{1}{Z'_N}\sum_{p\in \text{spec}(P_N)}\omega_N(O_p)e^{-p}.
\end{align}
Already, this is very reminiscent of the trace formula in CLPW. Using the GNS construction,
\begin{equation}
    \widehat{\text{tr}_N}(\pi_{\hat{\sigma}}(O))=\frac{1}{Z_N'}\sum_{p\in \text{spec}(P_N)}\braket{\Omega, \pi_{\hat{\sigma}}(O_p)\Omega}e^{-p}=\int \text{d}\nu_N(p)e^{-p}\braket{\Omega, \pi_{\hat{\sigma}}(O_p)\Omega}
\end{equation}
where $\nu_N:=\frac1{Z_N'}\sum_{p}\delta_{p}$ is an atomic measure. Since $Z_N'^{-1}=(\sum e^{-n\Delta E_N})^{-1}=\frac{1-e^{-\Delta E}}{1-e^{-N\Delta E_N}}\rightarrow \Delta E_N$,  $\text{d}\nu_Ne^{-p}$ converges weakly to the weighted Lebesgue measure $\text{d}pe^{-p}$ restricted to $\mathbb R_+$, and the normality of the trace gives us
\begin{equation}
    \widehat{\text{tr}_N}(\pi_{\hat{\sigma}}(O))\rightarrow \int_0^\infty \text{d}pe^{-p}\braket{\Omega, \pi_{\hat{\sigma}}(O_p)\Omega}=\widehat{\text{tr}}_W(\pi_{\hat{\sigma}}(\widehat O)),
\end{equation}
which is exactly the CLPW trace formula. This observation that the finite $N$ trace formula arises from replacing the measure by a discrete version is reminiscent of ideas of regularising the Plancherel measure of the edge mode group \cite{balasubramanian_entropy_2024}. Returning to our central decomposition of the finite $N$ algebra,
\begin{align}
    \widehat{\mathcal A}=\bigoplus_{k\in \text{spec}K_N} \widehat{\mathcal A}_{(k)}, \;\; \widehat{\text{tr}}_N(\widehat{O})=\sum_{k\in \text{spec}K_N} \frac{e^{-k}}{\widehat{Z}_N}\text{tr}(\widehat O_{(k)}),
\end{align}
we note that the sectors are labelled by $\text{spec}K_N\subset \widehat{\mathbb R}\cong \mathbb R$, and the vector space on which the $C^*$-algebra naturally acts is
\begin{equation}
    \mathcal V=\bigoplus_{k\in \text{spec}K_N}\mathcal V_k=\int_\oplus \text{d}\nu_N(k)\mathcal V_k,
\end{equation}
where we recall that $N\rightarrow \infty$ reproduces the Lebesgue measure, restricted to $\mathbb R_+$. We thus view finite $N$ as a regulator on the Plancherel measure on the dual group $\widehat{\mathbb R}$, the space of unitary irreducible representations of $(\mathbb R, +)$. This encourages us to look further at the connection to edge modes.

\subsection{Connection to edge modes}
The corner proposal \cite{Donnelly2016Local, Freidel2020Edge,Donnelly2023Matrix,ciambelli2023asymptoticsymmetriescornerproposal, CIAMBELLI2025139544, Ciambelli2024Quantum, ciambelli2025entanglemententropyquantumcorners} takes a Wignerian approach to quantum gravity. In the presence of a boundary at finite distance, some diffeomorphisms become physical, i.e. acquire non-trivial charges in the phase space of the finite region. These charges are paired with modes that live at the boundary, called edge modes. These diffeomorphisms form a corner group, and Wigner's analysis of the Poincar\'e group tells us that we can learn a lot about a theory from just from the unitary representations. 

Inspired by similar analyses in the context of lattice gauge theory, \cite{Donnelly2016Local} suggested the corner group forces the entropy of a finite region to take the form
\begin{equation}
    S_\llcorner(\rho_\llcorner)=\sum_{R\in \widehat G}p(R)(-\log p(R)+\log d_R+S_R(\rho_R)),
\end{equation}
where $\widehat G$ is the dual of some group $G$, $p(R)$ is a probability measure over $\widehat{G}$, $d_R$ a (effective) dimension, and $\rho_R$ is a representation-dependent `matter' density operator. Suppose that $p(R)$ is sharply peaked  around $R_0$ and that $\rho_R=\rho$ near $R_0$. Then
\begin{equation}
    S_\llcorner(\rho_\llcorner)=S_{R_0}(\rho)+\sum_{R\in \widehat {G_0}}p(R)(-\log p(R)+\log d_R)=S_{R_0}(\rho)-S(p\|d),
\end{equation}
where $p,d$ are functions supported on $\widehat{G_0}$, which we now take to be $\mathbb R_+$, and the second term is the relative Shannon entropy or KL-divergence. In the case where $S_{R_0}(\rho)=-S(\rho\|\rho_0)$ and $d(p)=e^{-p}$, we recover the form of the crossed product entropy for so-called quantum-classical states
\begin{equation}
    \widehat{S}(\widehat{\rho})=-S(\Psi\|\Omega)-S(|f|^2\|e^{-p}).
\end{equation}
We see that the crossed product entropy formula appears, at least formally, from the proposed edge mode entropy when the state is sharply peaked around a particular representation $R_0$, and the matter degrees of freedom are roughly independent of $R$. Since the representations correspond to a form of quantised geometry, such a state is one where the geometry is in a sharply peaked semiclassical state, such as the exterior of a large black hole with well-defined semiclassical area $A_0$, and the matter degrees of freedom are independent of the small fluctuations around $A_0$ that we allow. This is exactly the gravitational situation where the crossed product arises.

The crossed product and corner proposal lead us to believe that a finite region can be described by the following form of algebra 
\begin{equation}\label{eq:suggestion}
    \widehat{\mathcal A_N}=\int^\oplus_{\widehat{\text{QCS}_N}}\text{d}\mu_N(R)\mathcal A_{(R)}, \;\; \text{tr}(O)=\int_{\widehat{\text{QCS}_N}}\text{d}\mu_N(R)\text{tr}_R(O_{(R)}),
\end{equation}
where $\widehat{\text{QCS}}_N$ is some regularisation of the dual corner group and $\mu_N$ a (regularised) measure of the dual. Regularisations of the corner group were studied in \cite{Donnelly2023Matrix}, and discussed in abstract in \cite{balasubramanian_entropy_2024}.
We can make a more concrete suggestion than Eq~\eqref{eq:suggestion}. In \cite{Donnelly2023Matrix}, the authors identify
\begin{equation}
    G_N=\operatorname{U}(1)\times \operatorname{SU}(N)\times\operatorname{SU}(N),
\end{equation}
or rather its Lie algebra, 
as a compact deformation of the $3+1$ edge mode group (Lie algebra)
\begin{equation}
    G_\infty=\text{SDiff}(S^2)\ltimes C^\infty(S^2,\mathbb R).
\end{equation}
We can consider a sequence of finite dimensional algebras $\mathcal M_N$ that carry representations of $G_N$, such that $\mathcal M_N$ defines an AFD, and a suitable AFD reference frame $\mathcal R_N$  defined by a truncation of the Peter-Weyl sum. Then
\begin{equation}
    (\mathcal M_N\otimes \mathcal R_N)^{\alpha_N\otimes \beta_N}\rightarrow (\mathcal M_\infty\otimes \mathcal R_\infty)^{\alpha\otimes \beta}
\end{equation}
provides a suitable candidate for an algebra that can produce a (semi)finite crossed product algebra in a suitable representation, i.e.
\begin{equation}
    \text{`` }{}\pi((\mathcal M_\infty\otimes \mathcal R_\infty)^{\alpha\otimes \beta})=\mathfrak M\rtimes_\alpha G_\infty\text{ ''}
\end{equation}
Defining the right hand side is non-trivial, as the edge mode group $G_\infty$ is not locally compact. A definition of the crossed product by a subgroup $H\ltimes C^\infty(S^2,\mathbb R)\subset G_\infty$, where $H$ is a particular boost subgroup, and a derivation of the semifinite type was achieved in \cite{klinger2026generalizedentropyvonneumann}. With this subgroup it is significantly easier to show semifiniteness of the trace, as the modular flow corresponds to a central group \cite{PhysRevD.111.045006}. The more general case is still open. 
\section{Discussion}

\subsection{Conclusions}
We have used the hyperfiniteness of the gravitational crossed product as a hint, and constructed an explicit AFD for it, expanding on \cite{10.1007/BF02392041}. Specifically, motivated by the limitations of clocks in gravity, i.e. the apparent failure of the norm-$1$ condition, we have used finite resource clocks to construct a sequence of finite dimensional invariant algebras that recover the crossed product in the inductive limit. These results are expressed in the three theorems, which prove the existence of SOT convergent sequences of algebras for the clock, field and crossed product respectively. At finite $N$, our construction can be easily compared to the corner proposal, and shows that the crossed product arises formally from a suitable semiclassical limit of it. This points towards regularisation of the corner symmetry group as a fruitful direction. In constructing a finite dimensional approximation to the crossed product, we proved several results independently of, yet overlapping with \cite{akers}. These include a new UHF construction of a type III$_1$ factor using the ratio set, albeit also different from the construction in \cite{akers}, and an analysis of periodic clocks using the methods of Holevo. Finally, we prove that the invariant operators of both the clock and matter algebras produce a type II$_1$ factor in the large $N$ limit.  

There are, however, several immediate limitations to our work. First, the modular flow we constructed on the type III$_1$ algebra has periodic orbits, so we do not expect that our representation is unitarily equivalent to a QFT on a smooth spacetime. Second, while our motivation for the AFD construction came from the gravitational interaction of clocks with every other system, we did not model that interaction explicitly. Doing so would not stop the finite $N$ algebra from having a trace given by the Gibbs state of the constraint, however it would make the AFD construction less clear. Interestingly, a suitable gravitational interaction could break the periodicity and force the modular flow to have no periodic orbits. We leave this to future work.

\subsection{Relation to Akers et al.}\label{sec:relation}
As discussed in the introduction, there is significant overlap between our results and those in Akers et al. \cite{akers}. As there, we construct a type III$_1$ algebra from a UHF using the methods of Araki-Woods. We also construct a model of the clock, called the area operator in Akers et al., as a finite dimensional system. Both works also show that the resulting invariant operators form a type II$_1$ algebra in the large $N$ limit.

However, our independent works differ in motivation, technical details, and application. Our work is motivated by the limitations of gravitating clocks, while Akers et al. are motivated by the tension between the holographic prediction of a finite dimensional algebra with a large centre and the continuum crossed product being a factor. At the level of technical details, while we prove similar results, they do not imply each other. For example, our AFD construction of the type III$_1$ algebras relies on quite different finite $N$ algebras and Hamiltonians, and so while the proofs naturally both use the ratio set, neither result follows from the other, and the resulting algebras are most likely not unitarily equivalent. Finally, while their results focus on the embeddings as a choice of regularisation and study the split between terms in the generalised entropy as a reflection of this, we apply our finite $N$ algebras to the corner proposal and show that the constructions are very similar. We therefore regard these independent constructions as complementary. 

\section{Acknowledgements}
The results presented here arose as part of a larger project into the quantum foundations perspective on crossed products and gravitational algebras with Anne-Catherine de la Hamette, Viktoria Kabel, Lin-Qing Chen, and \v{C}aslav Brukner, to whom I am grateful for encouragement in the process of writing this shorter, more focused note as well as significant and invaluable discussions over the course of the larger project. 
\section{AI statement}
ChatGPT 5.4 was used to diagnose and help with a significant error in a previous version of the proof of the type III$_1$ property. The author takes full responsibility for the correctness of all results. 
\bibliography{ references-2, refs2}

\appendix
\section{Proof of Theorem \ref{lemma:clocks}}
\begin{proof}
    It turns out to be easier to prove these results in the full Hilbert space $\mathcal H=L^2(\mathbb R, \text{d}p)$. We consider $[\tilde T, \tilde P]=i$ where $\tilde P$ is the momentum operator associated to $\text{d}p$. 
    
    Using $L^2(\mathbb R)\cong l^2(\mathbb Z)\otimes L^2([0, \Delta E_N))$, we define $\tilde{\operatorname{T}}_N$ as the PVM over $[-\mathcal T/2, \mathcal T/2]$ with 
    \begin{align}
        \tilde K_N(p,p')&=\Delta E_N\sum_{j\in \mathbb Z}\delta(p-p'-j\Delta E_N).
    \end{align}
    It is identified with the Fourier transform of the first factor in the Hilbert space decomposition. Then for smooth wavefunctions,
    \begin{equation}
        \braket{\psi,(\tilde{\operatorname{T}}_N(I)-\tilde{\operatorname{T}}(I))\psi}\rightarrow 0
    \end{equation}
    because the kernel $\tilde K_N(p,p')$ converges to $1$ as a distribution. This extends to all wavefunctions by uniform boundedness. Since both $\tilde{\operatorname{T}}_N(I),\tilde{\operatorname{T}}(I)$ are PVMs, weak operator convergence implies strong operator convergence,
    \begin{equation}
        \|(\tilde{\operatorname{T}}_N(I)-\tilde{\operatorname{T}}(I))\psi\|^2=\braket{\psi, (\tilde{\operatorname{T}}_N(I)-\tilde{\operatorname{T}}(I))^2\psi}=\braket{\tilde{\operatorname{T}}_N(I)+\tilde{\operatorname{T}}(I)}-2\Re\braket{\psi, \tilde{\operatorname{T}}_N(I)\tilde{\operatorname{T}}(I)\psi}\rightarrow 0.
    \end{equation}
    Since $\tilde{\operatorname{T}}_N$ commutes with the projection $\chi_{[0,N\Delta E_N)}(P)$, we get $\hat{\operatorname{T}}_N(I)\rightarrow \hat{\operatorname{T}}(I)$ for all bounded Borel sets. Eq~\eqref{eq:cov} follows from Holevo section 3.8 and that $v_N$ is a $*$-homomorphism. 
\end{proof}
\section{Proof of Theorem \ref{thrm:typeII}}
Our proof is based on the following commutative diagram. The rightmost $N\rightarrow \infty$ was demonstrated by Takesaki \cite{10.1007/BF02392041}, while lemma \ref{lemma:crosed_by_clocks} almost proves the rightmost unitary equivalences. 

\[\begin{tikzcd}
	{\pi_{\hat\sigma}(\widehat{\mathcal A}_{N,N'})} && {\pi_{\hat\sigma}(\widehat{\mathcal A}_{N,\infty})} & {(\mathfrak A_N\otimes B(L^2(\mathbb R_+))^{\alpha\otimes \beta})} & {\Pi_+\mathfrak A_N\rtimes_\alpha\mathbb R\Pi_+} \\
	\\
	&& {\pi_{\hat\sigma}(\widehat{\mathcal A}_\infty)} & {(\mathfrak A\otimes B(L^2(\mathbb R_+))^{\alpha\otimes \beta})} & {\Pi_+\mathfrak A\rtimes_\alpha\mathbb R\Pi_+}
	\arrow["{N'\rightarrow \infty}", from=1-1, to=1-3]
	\arrow["{N=N'\longrightarrow\infty}"', from=1-1, to=3-3]
	\arrow["\cong", tail reversed, from=1-3, to=1-4]
	\arrow["{N\rightarrow \infty}", from=1-3, to=3-3]
	\arrow["\cong"', tail reversed, from=1-4, to=1-5]
	\arrow["{N\rightarrow \infty}", from=1-4, to=3-4]
	\arrow["{N\rightarrow \infty}"', from=1-5, to=3-5]
	\arrow["\cong", tail reversed, from=3-3, to=3-4]
	\arrow["\cong"', tail reversed, from=3-5, to=3-4]
\end{tikzcd}\]

We define the following pure states $\vartheta_N(\cdot)=\frac1{Z'_N}\sum_{n,m}\braket{n|\cdot|m}e^{-(n+m)\Delta E_N/2}$ on $\mathcal C_N$ and note that clock coherences in this state are unobservable by invariant observables,
\begin{equation}
    \braket{h,p|h_1, k-h_1}\braket{h_2,k-h_2|h,q}=\delta_{h_1,h_2}\delta_{p,k-h_1}\delta_{q,k-h_2}=\delta_{h_1h_2}\delta_{p,q},
\end{equation}
which explains why the kinematical state is taken to be pure on the clock in the CLPW construction. We now prove that the GNS representation of the AFD $\mathcal C_\infty$ in the state $\vartheta_\infty$ reproduces $(B(L^2(\mathbb R_+)), \mathbb R, \beta)$.

\begin{lemma}\label{lemma:clocklim}
    The inductive limit of the clock dynamical system $(\pi_{\vartheta}(\mathcal C_N)'', \mathbb R, \gamma_N)$, denoted $(\mathfrak C, \mathbb R, \gamma)$ is unitarily equivalent to $(B(L^2(\mathbb R_+)), \mathbb R, \beta)$, where $\vartheta=\braket{g|\cdot|g}$, $g(p)=e^{-p/2}$, and $\gamma$ is the flow generated by $\pi_\vartheta(e^{-itP_\infty})$.
\end{lemma}
\begin{proof}
    By theorem \ref{lemma:clocks}, we know that $v_N(\mathcal C_N)\subset B(\mathcal H_+)$ and that $v_N(e^{-itP_N})\rightarrow e^{-it\hat P_+}$ strongly for all $t$. Let $v_\infty$ be the $*$-homomorphism from $C_\infty$ to $B(\mathcal H_+)$ defined as the limit of $v_N$. This is well defined as $v_{4N}(\delta_N(\mathcal C_N))=v_N(\mathcal C_N)$. Note that 
    \begin{equation}
        g(p)=e^{-n\Delta E_N/2}
    e^{-kN\Delta E_N/2}e^{-e/2},
    \end{equation}
    so $\ket{g}$ is a product state with respect to the Hilbert space decomposition, and its restriction to the image of $\mathcal C_N$ is still pure, and coincides with $\vartheta_N$, thus $\vartheta$ is pure, $\pi_\vartheta(\mathcal C_\infty)''$ is irreducible and isomorphic to $B(\mathcal K)$ for some separable Hilbert space. Let 
    \begin{equation}
        U_0:\pi_\vartheta(C)\Omega_\vartheta\mapsto v_\infty(C)\ket{g}.
    \end{equation}
    Then $U_0$ is isometric: $|\pi_\vartheta(C)\Omega_\vartheta|^2=\vartheta(C^\dagger C)=|v_\infty(C)g|^2.$, and extends to a unitary $U:\mathcal K\rightarrow \overline{v_\infty(\mathcal C_\infty)\ket{g}}$. 

    We now show that $\ket{g}$ is cyclic for $v_\infty(\mathcal C_\infty)$ on $\mathcal H_+$. Since $g$ is non-zero almost everywhere on $\mathbb R_+$, it follows that $\overline{L^\infty(\mathbb R_+)\ket{g}}=L^2(\mathbb R_+)$. Since $e^{-it\hat P_N}\rightarrow e^{-it\hat P_+}$ strongly, it follows that $\hat P_+$ is affiliated to $v_\infty(\mathcal C_\infty)''$, and its projections generate $L^\infty(\mathbb R_+)$. Thus, $\ket{g}$ is cyclic, and $U\pi_\vartheta(\mathcal C_\infty)''U^\dagger =v_\infty(\mathcal C_\infty)''= B(\mathcal H_+)$, specifically $U\pi_\vartheta (\cdot)U^\dagger =v_\infty$. Finally, we note that $U\pi_\vartheta(P_N)U^\dagger = \hat P_N$, and so $U\pi_\vartheta(e^{-itP_\infty})U^\dagger=e^{-it\hat P_+}$. It then holds that $e^{-i\hat P_N}\rightarrow e^{-i\hat P_+}$ strongly. Thus 
    \begin{equation}
        (\pi_\vartheta(\mathcal C_\infty)'', \mathbb R,\gamma)\simeq (B(L^2(\mathbb R_+)), \mathbb R, \beta) 
    \end{equation}
    as dynamical systems. 
\end{proof}
Since the GNS representation of a product state is the product of the GNS representations, we have from lemma \ref{lemma:clocklim}
\begin{equation}
    \pi_{\omega\otimes \vartheta}(\mathcal A_\infty\otimes \mathcal C_\infty)''=\pi_\omega(\mathcal A_\infty)''\otimes \pi_\vartheta(\mathcal C_\infty)''=\mathfrak A\otimes \mathfrak C\simeq\mathfrak A\otimes B(L^2(\mathbb R_+)).
\end{equation}
By lemma \ref{lemma:crosed_by_clocks}, the algebra $(\mathfrak {A}\otimes \mathfrak C)^{\alpha\otimes \gamma}\simeq(\mathfrak A\otimes B(L^2(\mathbb R_+))^{\alpha\otimes\gamma}$ is a type II$_1$ factor, and by construction it is hyperfinite.

The remaining question is if
\begin{equation}\label{eq:final}
    \pi_{\hat\sigma}(\widehat{\mathcal A}_\infty)''\overset{?}{=}(\mathfrak {A}\otimes \mathfrak C)^{\alpha\otimes \gamma}\simeq (\mathfrak A\otimes B(L^2(\mathbb R_+))^{\alpha\otimes\gamma}.
\end{equation}
To answer it, we appeal to the commutative diagram and prove the top left unitary equivalence and leftmost $N$ limit. 
\begin{lemma}
    The $N'$ inductive limit of $\mathfrak B_{N,N'}:=(\mathfrak A_N\otimes \mathfrak C_{N'})^{\alpha\otimes \gamma}$ is equal to $(\mathfrak A_N\otimes \mathfrak  C)^{\alpha\otimes \gamma}\simeq \Pi_+\mathfrak A_N\rtimes_\alpha \mathbb R\Pi_+$.
\end{lemma}
\begin{proof}
    Let $\yen_{N,N'}(A)=\int_\mathbb R\alpha_t(A)\otimes \text{d}\hat{\text{T}}_{N'}(t)$ be a map from $\mathfrak A_N$ to $(\mathfrak A_N\otimes \mathfrak C_{N'})^{\alpha\otimes \beta}=\widehat{\mathfrak B}_{N,N'}$. By theorem \ref{lemma:clocks}, $\hat{\operatorname{T}}_{N'}\rightarrow \hat{\operatorname{T}}$ strongly as POVMs. Since $\mathfrak A_N$ is finite dimensional, and strong convergence of a POVM implies strong convergence of integrals of bounded measurable functions, 
    \begin{equation}
        \yen_{N,N'}(A)\rightarrow \widehat A\in \yen_N(A), \;\; e^{-it\hat P_{N'}}\rightarrow e^{-it\hat P_+}
    \end{equation}
    strongly. Since the crossed product commutation theorem tells us that these limits generate the invariant algebra $(\mathfrak A_N\otimes \mathfrak C)^{\alpha\otimes \beta}$, and unitary equivalence follows from lemmas \ref{lemma:crosed_by_clocks} and \ref{lemma:clocklim}, we are done.
\end{proof}
Finally, we use the fact that the iterative inductive limits $\lim_{N}\lim_{N'}\widehat{\mathfrak B}_{N,N'}$ are equal to the diagonal inductive limit $\lim_N\widehat{\mathfrak A}_N$, $\pi_{\omega\otimes \vartheta}(\widehat{\mathcal A}_\infty)''$ is a type II$_1$ hyperfinite factor. Since $\omega\otimes \vartheta$ and $\hat\sigma$ agree on $\widehat{\mathcal A}_\infty$, $\hat\sigma=\omega\otimes \theta|_{\widehat{\mathcal A}_\infty}$ defines the unique faithful normal trace, and so $\pi_{\hat\sigma}(\widehat{\mathcal A}_\infty)''$ is a type II$_1$ hyperfinite factor with unique trace $\hat\sigma$. 
\end{document}